\documentclass[sigconf]{acmart}

\setcitestyle{round}

\usepackage{graphicx} 
\usepackage{subcaption}
\usepackage{float}
\usepackage[utf8]{inputenc}
\usepackage{textgreek}
\usepackage{cuted}
\usepackage{caption}

\AtBeginDocument{%
  }

\setcopyright{acmlicensed}
\copyrightyear{2026}
\acmYear{2026}
\setcopyright{cc}
\setcctype{by}
\acmConference[IVA 2026]{ACM International Conference on Intelligent Virtual Agents}{September 07--11, 2026}{Puebla, Mexico}
\acmBooktitle{ACM International Conference on Intelligent Virtual Agents (IVA 2026), September 07--11, 2026, Puebla, Mexico}
\acmDOI{10.1145/3806774.3827983}
\acmISBN{979-8-4007-2647-7/2026/09}

\begin{document}

\title[Passing the Pact: Common Ground Building \& Audience Design in Multiparty Human-Agent Communication]{Passing the Pact: Comparing Common Ground Building and Audience Design In Multiparty Human and Human-Agent Collaborative Communication}

\title{Passing the Pact: Comparing Common Ground Building and Audience Design In Multiparty Human and Human-Agent Collaborative Communication}

\author{Rhys Jacka}
\orcid{0009-0006-1422-2108}
\affiliation{
    \institution{University College Dublin}
    \city{Dublin}
    \country{Ireland}
    }
\email{rhys.jacka@ucdconnect.ie}

\author{Paola R. Pe\~{n}a}
\orcid{0000-0002-6371-8074}
\affiliation{
    \institution{University College Dublin}
    \city{Dublin}
    \country{Ireland}
    }
\email{paola.pena@ucd.ie}

\author{Megan Nyhan}
\orcid{0009-0001-5311-4146}
\affiliation{
    \institution{University College Dublin}
    \city{Dublin}
    \country{Ireland}
    }
\email{megan.nyhan@ucdconnect.ie}

\author{Kate Walsh}
\orcid{0009-0001-0826-8226}
\affiliation{
    \institution{University College Dublin}
    \city{Dublin}
    \country{Ireland}
    }
\email{kate.walsh2@ucdconnect.ie}

\author{Sophie Leonard}
\orcid{0000-0002-2846-5366}
\affiliation{
    \institution{Trinity College Dublin}
    \city{Dublin}
    \country{Ireland}
    }
\email{sleonard@tcd.ie}

\author{Holly Branigan}
\orcid{0000-0002-7845-8850}
\affiliation{
    \institution{The University of Edinburgh}
    \city{Edinburgh}
    \country{United Kingdom}
    }
\email{holly.branigan@ed.ac.uk}

\author{Vincent Wade}
\orcid{0000-0001-6133-5160}
\affiliation{
    \institution{Trinity College Dublin}
    \city{Dublin}
    \country{Ireland}
    }
\email{vwade@tcd.ie}

\author{Benjamin R. Cowan}
\orcid{0000-0002-8595-8132}
\affiliation{
    \institution{University College Dublin}
    \city{Dublin}
    \country{Ireland}
    }
\email{benjamin.cowan@ucd.ie}

\renewcommand{\shortauthors}{Jacka et al.}

\renewcommand{\shorttitle}{Passing the Pact: Comparing Common Ground Building and Audience Design In Multiparty Human \\and Human-Agent Collaborative Communication}

\begin{abstract}
Common ground building and audience design are critical for successful collaborative communication, yet little is known about how these operate during multiparty conversations involving speech agents. Through observing the creation and use of conceptual pacts within a tangram-based referential communication task, we compare how people take varying levels of interlocutor knowledge into account when in multiparty human-human and human-agent collaborative dialogues. Our findings show that, although participants used previously negotiated conceptual pacts similarly with less knowledgeable human and agent partners, people were more sensitive to varying knowledge levels in human-human rather than human-agent multiparty dialogue, elaborating more when using these pacts. The implications of these findings are discussed regarding the use and maintenance of conceptual pacts, common ground building and audience design within human-agent multiparty dialogues.
\end{abstract}


\maketitle

\section{Introduction}
Successful communication depends on establishing common ground between speakers \cite{clark_grounding_1991, clark_using_1996, horton_when_1996}. Dialogue partners develop a shared set of assumptions about what they mutually know, believe, and accept (termed \textit{common ground}); establishing that each utterance has been understood as the speaker intended \cite{clark_using_1996}. As part of this process, speakers often form what are known as conceptual pacts; shared (though often implicit) agreements about how to describe or refer to something within a conversation that form part of the common ground between speakers. These collaboratively established and mutually understood references \cite{brennan_conceptual_1996}  are often partner-specific, such that when a new dialogue partner is introduced, speakers may need to modify or re-establish referring expressions \cite{brennan_conceptual_1996, yoon_aim_2018}. When doing this, speakers engage in a process known as audience design, which involves tailoring their utterance to meet the communicative needs and knowledge state of a specific dialogue partner \cite{bell_language_1984, clark_audience_1982, clark_using_1996, horton_when_1996}. Audience design in particular has been identified as critical to successful and efficient communication with both human and machine partners \cite{clark_using_1996}. Much of the work on common ground and audience design in both human and machine dialogue has focused on dyadic interaction. Yet collaborative dialogue often involves multiple partners. In multiparty contexts, these communicative processes become more complex, as speakers must manage common ground and tailor their utterances across multiple dialogue partners simultaneously, who may vary in their shared knowledge \cite{anderson_achieving_2006, branigan_perspectives_2006}. Recent work on human dialogue shows that speakers tend to \textit{aim low} in multiparty dialogues by adapting their utterances to help the partner with the least shared knowledge through elaborating, whilst trying to maintain the use of agreed pacts with more knowledgeable partners \cite{yoon_adjusting_2014, yoon_aim_2018, yoon_contextual_2019}. We currently do not know how these effects manifest in human-agent multiparty dialogue. With the growing interest in human-AI collaboration, it is critical that we develop a deeper understanding of such concepts \cite{dafoe_cooperative_2021}, particularly in multiparty human-agent teams. 
Our work contributes to such understanding through a controlled two-phase multiparty referential communication game whereby a pair of naive participants (a Director and a Matcher) are tasked in the first phase with developing conceptual pacts (i.e. shared knowledge within common ground) of novel tangram objects and then in the second phase the Director is tasked with describing these same objects to both the first Matcher and a new partner without such shared knowledge (i.e. Matcher 2) who is either a human or a speech agent. Echoing human-human work \cite{yoon_contextual_2019}, we found that participants maintained the use of the established conceptual pacts with both human and speech agent new partners that lacked previous shared knowledge with the Director. However, participants engaged in audience design more readily (i.e., elaborated more) with the human than the speech agent new partner. This suggests that within multiparty dialogue where knowledge is asymmetric, rather than defaulting to increased audience design with agents \cite{rothwell_comparison_2021}, people may take an agent’s communicative needs into account less than a human partner's. We discuss possible interpretations for this, addressing perspective-taking processes, cognitive strategies and partner-specific communicative flexibility within human-agent multiparty collaborative communication. 

\section{Related Work}
\subsection{Perspective Taking, Common Ground \& Conceptual Pact Building in Dialogue} 
Psychological mechanisms of dialogue frame the cognitive basis of conversation as an adaptation between two or more people involved in seeking mutual understanding \cite{barr_perspective_2006}. Work within the field of psycholinguistics focuses specifically on explaining how such adaptation is achieved and how it influences language production and comprehension. Within the field, it is known that individuals often tend to adapt their language and behaviour based on their audience (termed audience design \cite{bell_language_1984}). This process is informed by individuals engaging in perspective-taking, that is, inferring the mental states, intentions, shared knowledge and beliefs of their communication partners \cite{brennan_partner-specific_2009, krauss_perspective-taking_1991}, using this shared knowledge to drive language production \cite{clark_using_1996}. The concept of grounding in communication is essential for effective collaborative dialogue between humans \cite{clark_grounding_1991} and machines \cite{brennan_grounding_2014}. Grounding refers to the establishment of mutual understanding and shared knowledge between conversational participants. It comprises four key elements: attention, intention, mutual beliefs, and coordination \cite{clark_using_1996}. Successful communication relies on the continuous alignment of these elements to maintain shared knowledge and understanding of mental representations, known as \textit{common ground}. Common ground, the grounding process along with perceptions of partner capabilities (termed partner models \citet{doyle_what_2021} in human-machine dialogue research), are key drivers of audience design and perspective-taking in dialogue \cite{clark_using_1996}. Within perspective-taking and common ground research, common ground building between dialogue partners is studied by observing the development and use of conceptual pacts - jointly negotiated and mutually agreed descriptions to refer to shared objects. Establishing conceptual pacts is an essential consideration when building common ground and refers to how speakers negotiate meaning and coordinate their mental representations of referents to achieve mutual understanding during communication between dyads or groups \cite{brennan_conceptual_1996}. Previous work shows that people are likely to design their lexical choices based on what they think their listeners know, and that they therefore tend to maintain conceptual pacts by repeating, or aligning with, their partners' lexical choices \cite{brennan_conceptual_1996, clark_using_1996}.

\subsection{Communication in Human-Agent Dialogue}
In the context of human-agent dialogue, users may adopt language choices that reflect their perceived relationship or social identity vis-a-vis the machine partner \cite{nass_computers_1994}. There have been studies that have used and explored psycholinguistic approaches to understand and facilitate collaborative dialogue with machine partners \cite{schmader_conceptual_2019, pena_audience_2023, loy_perspective_2023}. There is work that explores the conceptual implications of audience design (also termed allocentric language production - \citet{shore_egocentric_2012}) within both human-agent and human-human interactions \cite{schmader_conceptual_2019, loy_perspective_2023}. Through controlled experiments, these papers analysed how speakers adjust their language based on their perception of the audience, illustrating that speakers alter their communication to align with the characteristics and expectations they have of their conversational partners. These findings support an audience design account of language production involving machine and human partners, highlighting its significance in shaping the dynamics of human-machine communication \cite{rothwell_comparison_2021}. An allocentric account of language production in human-machine dialogue is also supported by other studies. For instance, work by \citet{branigan_role_2011} shows that people tend to align their lexical choices more often when interacting with a machine partner than when interacting with a human partner, with increased alignment thought to be evidence of audience design. Other evidence of allocentric production in communication with machine partners involves adaptations such as the use of simplified referring expressions \cite{schmader_conceptual_2019} and prosodic adjustments \cite{cohn_prosodic_2021}. Such patterns have been interpreted as evidence that speakers adjust their speech because they perceive machine partners as at-risk listeners who may require clearer or more accessible input \cite{branigan_linguistic_2010, cowan_voice_2015, luger_like_2016, jaber_cooking_2024, oviatt_linguistic_1998}.
However, recent work has highlighted that audience design may not be the only mechanism present in human-machine dialogue. Findings from \citet{pena_audience_2023, cowan_whats_2019} indicate that, although people do show allocentric behaviour by taking their partner’s perspective and knowledge into account when choosing referring expressions, they can also be egocentric in dialogue with agents. That is, when conversing with a machine partner as opposed to a human, individuals are also inclined to reflect an egocentric perspective when they construct referring descriptions, by considering objects exclusively available to themselves rather than their partner. For instance, in a spatial perspective-taking task where listeners had to interpret ambiguous instructions from a machine or human partner, individuals tended to process the command based on their viewpoint more often when interacting with the agent as opposed to another person \cite{loy_perspective_2023}. In addition, the role of the machine partner has an impact on such processes. People who see the agent as part of the collaborative task tend to behave more egocentrically than when the agent is seen as separate from the collaborative task \cite{pena_audience_2023}. This suggests that the mechanism used to inform utterance construction can depend on the perceived availability of information as well as the task and role of the agent. This \textit{egocentric-allocentric duality} was also found in recent work comparing dialogues between second language (L2) learners with either a human or computer partner \cite{dombi_common_2022}.

\subsection{Multiparty Human \& Human-Agent Dialogue}
Current work on common ground building and audience design in human-agent dialogue focuses almost exclusively on dyads. However, observations of real-world interactions with speech agents highlight the multiparty nature of such interactions. Speech agents tend to be conversational participants within ongoing human social encounters \cite{porcheron_voice_2018}, where talk is publicly produced and accountable to both human co-participants and the device \cite{porcheron_voice_2018}. Within these contexts, users must simultaneously manage multiple audiences, both human and agent, when designing their utterances. In recognition of this, recent work has emphasised the need to move beyond dyadic encounters \cite{dahiya_survey_2023}, highlighting the challenge of understanding the complex social mechanics of multiparty dialogue. Researchers have suggested rethinking agent design so agents can act as \textit{genuine participants} rather than mere transactional tools or side participants \cite{fang_unraveling_2026}. This highlights the need to expand the research landscape to explore how speech agents can facilitate and cooperate in a multiparty human–machine interaction \cite{dafoe_cooperative_2021, wagner_survey_2025}.  
Yet currently, there is limited research on multiparty human-agent dialogue; what there is focuses on conversational patterns, turn-taking dynamics \cite{johansson_opportunities_2015}, and strategies for maintaining engagement in multiparty human dialogues, exploring how to leverage such patterns to improve the naturalness and effectiveness of communication between humans and machines \cite{gilmartin_explorations_2018}. Other research has also worked toward designing agents for mixed human-agent teams, implementing components such as belief-desires-intentions or theory of mind representations \cite{castelfranchi_modelling_1998, fong_survey_2003} as well as coordination rules, mechanisms and task assignment algorithms \cite{dahl_multi-robot_2009, luo_distributed_2015, tambe_towards_1997} and computational shared mental models \cite{scheutz_framework_2017}. In terms of user language production, recent work suggests that people reuse specific vocabulary and established common ground from one device to another \cite{knutsen_ComGrndWithHMD_2025}, replicating findings amongst human speakers when transitioning between different human partners \cite{yoon_aim_2018, yoon_contextual_2019}. 

Work on human-human multiparty dialogue shows that during multiparty communication, speakers adapt their conceptual pacts based on their assumption of the audience's knowledge and perspectives \cite{yoon_contextual_2019}. In these contexts, speakers tend to consider their own and their listeners’ perspectives when choosing reference expressions based upon the task goal \cite{yoon_influence_2012}, and often employ an \textit{aim low} strategy, where speakers simplify and elaborate their descriptions to ensure they are understood by all listeners \cite{yoon_aim_2018}. These studies suggest that, like in dyadic interaction, people tailor their communication to suit listener needs in conversational contexts \cite{yoon_influence_2012, yoon_aim_2018, yoon_contextual_2019}. Importantly, in multiparty dialogues, speakers demonstrate flexibility in adhering to conceptual pacts when conversing with multiple partners, adjusting their language to accommodate the needs of conversational partners \cite{yoon_adjusting_2014}. Such evidence supports an allocentric account to using conceptual pacts and common ground \cite{duncan_signals_1972, clark_using_1996} in multiparty dialogues when there is asymmetry in shared knowledge between dialogue partners.

\subsection{Motivations, Research Aims \& Hypotheses} \label{ResearchAims}
Understanding the intricacies of multiparty dialogue is crucial for designing collaborative speech agents that can seamlessly integrate into collaborative settings and effectively facilitate group dialogue. The current study specifically compares how speakers take differences in shared knowledge into account in multiparty human-human and human-agent collaborative dialogue. Our study used a controlled two-phase multiparty referential game whereby a human-human dyad (a matcher and a director) would initially form conceptual pacts (sorting trials- phase 1 - see Section \ref{SortingTrail}) and we observed whether speakers then reused, elaborated, or abandoned these pacts when a new partner (i.e. one that did not share this knowledge - either a human or agent- termed Matcher 2) joined the group (testing trial- phase 2- see Section \ref{TestingTrail}). We hypothesise that:

\begin{itemize}
    \item \textbf{H1)} There will be a statistically significant effect of partner type (human vs agent) on the sharing of established pacts when describing tangrams to Matcher 2. 
    \item \textbf{H2)} There will be a statistically significant effect of partner type (human vs agent) on the elaboration of established pacts when describing tangrams to Matcher 2.
    \item \textbf{H3)} There will be a statistically significant effect of partner type (human vs agent) on the abandonment of established pacts when describing tangrams to Matcher 2.
    \item \textbf{H4)} There will be a statistically significant effect of partner type (human vs agent) on the use of disfluencies when describing tangrams to Matcher 2. 
    \item \textbf{H5)} There will be a statistically significant effect of partner type (human vs agent) on change in expression length from the sorting trial when describing tangrams to Matcher 2 in the testing trial.
\end{itemize} \vspace{-1em}

\section{Method}
\subsection{Participants}
64 participants (32 pairs- 31 men, 31 women, 1 non binary and one self-described as “he/him” and “they/them” ) recruited from staff and students at the University via email and through snowball sampling took part in the study (mean age = 23.6 yrs, SD = 5.78 yrs). All participants were Irish nationals and self-identified as native speakers of Irish English. All participants also declared they had normal to corrected hearing and vision, as well as no known cognitive impairments. 53.1\% of participants reported secondary school as their highest level of education (N = 34), while 14.1\% of participants held a Bachelor’s degree (N = 9), 25\% held a Master's or higher (N = 16), and 7.8\% had a Vocational Qualification (N = 5). The majority of the sample reported using speech agents ‘rarely’ (N = 31, 48.4\%) or ‘never’ (N = 14, 21.9\%), with few reporting using them ‘a few times per week’ (N = 9, 14.1\%), ‘a few times per month’ (N = 6, 9.4\%), and ‘daily’ (N = 4, 6.3\%). Most of the sample stated they did not currently use a specific speech agent (N = 26, 40.63\%) with others using Google Assistant (N = 13, 20.3\%), followed by Amazon Alexa (N = 12, 18.8\%) and Apple’s Siri (N = 11, 17.2\%), with two participants selecting  ‘other’ (3.2\%), mentioning the use of a GPT Assistant and that their use varies on programme and browser.

\subsection{Experimental Design \& Materials}
\subsubsection{Materials \& Procedure}
The study received ethical clearance from the University’s ethics committee, being deemed low risk. The study took place in person within the lab. Upon arrival, two participants were greeted and briefly introduced to one another before being seated separately, with a partition obstructing their view of one another and their respective visual fields. Participants first reviewed the experiment information sheet, which was further explained verbally by the researcher. They were given the option to either proceed or withdraw; if proceeding, they were asked to give consent to take part in the study by completing a consent form, which explained what data would be collected and how it would be used. Participants then completed a short demographic questionnaire, including age, nationality, gender, native language status, vision and hearing status, and any diagnosed speech or cognitive impairments. Participants then took part in a referential communication task adapted from \citet{yoon_contextual_2019}, using abstract tangram images adapted from \citet{slocum_tangram_2004}. The task consisted of two phases: Sorting Trials and Testing Trials.

\paragraph{\textbf{Sorting Trials (Phase 1)}} \label{SortingTrail}
The two participants were randomly assigned the roles of Director and Matcher. Both participants viewed a set of 16 abstract tangram images arranged in a 4 × 4 grid (See Appendix \ref{A1}). The Director saw the images in a fixed arrangement, while the Matcher saw the same images in a randomised configuration that was interactive.
The Director’s task was to describe each image in order to allow the Matcher to rearrange the grid to match the Director’s arrangement. The task was collaborative, allowing participants to freely communicate in order to complete the grid. This interaction enabled participants to establish (i.e. to ground) conceptual pacts for each of the tangrams in the grid, thereby building common ground.
Participants were given task instructions both verbally and in writing, and an example trial was provided to ensure understanding. They were encouraged to work systematically (e.g., left to right) and to indicate when they had completed the grid before proceeding. The sorting trials were repeated across five rounds using the same set of tangram images. Before the experiment, the grid arrangements were independently randomised and pre-set for the Director and the Matcher, ensuring that the two participants navigated completely different spatial layouts during gameplay. Dyads were counterbalanced to ensure equal representation of same-gender and mixed-gender pairings across roles within the sample. 

\paragraph{\textbf{Testing Trial (Phase 2)}} \label{TestingTrail}
Following the Sorting Trials, a third participant (Matcher 2) was introduced. This participant was either a simulated speech agent (Agent Condition - see Section 3.2.2 for details) or a lab team member posing as a naive participant, acting as a confederate (Human Condition - see Section 3.2.2 for details). All participants remained seated separately to prevent visual communication and were instructed both verbally and in writing about the next phase of the game, with an example trial provided to ensure understanding. 
In this phase, participants completed a second referential communication task using a reduced set of four tangram images selected from the original set of 16 (See Appendix \ref{A2}). Each set contained one target and three distractors, taken from the group of tangrams used in Phase 1, with the selection and arrangement randomised and predetermined. Both matchers viewed identical sets of four images, while the Director’s display indicated the target image in a red outline.
The Director’s task was to describe the target image so that both Matcher 1 and Matcher 2 could correctly identify it. The director could not give directional information. Matcher 1 selected an image based on the Director’s description and indicated readiness to proceed. Matcher 2 followed a controlled response pattern depending on the condition, waiting until the Director had finished speaking before indicating readiness (See Section 3.2.2 for details). Communication from matchers was restricted to signalling task completion (e.g., “I am ready”). The Testing Trials consisted of 16 rounds, with each tangram serving once as the target. The trial order was predetermined so that all participants experienced the same sequence.

\paragraph{\textbf{Post-Task}}
After completing the task, the two participants (i.e. Director and Matcher 1) filled out a short open-ended questionnaire describing their experience and any communicative strategies they had used. Finally, participants were debriefed regarding the nature of Matcher 2 in their condition and were thanked for their participation.

\subsubsection{Experimental Conditions}
Participant pairs (i.e. Director and Matcher 1) were randomly assigned to one of two partner type conditions in a between-participants design.

In the \emph{Human condition} (N= 32- 16 males, 15 females, and 1 non-binary participant; 16 pairs - Director: 8 male, 7 female, and 1 non-binary; Matcher 1: 8 male and 8 female participants), the third partner that was introduced within the second phase of the task (i.e. Matcher 2) was a human confederate and a member of our lab team. Participants were informed that their third partner was another recruited participant who had been completing a separate task in a different room; they were told this individual had no prior knowledge of the first phase and was waiting to join the study for the second phase. During the game, the confederate simulated participating in the matching task and provided scripted verbal feedback (i.e. \textit{“I am ready”}) once the Director had stopped describing the shape for each round. 

In the \emph{Agent condition} (N=32- 15 males, 16 females, 1- self-describe their gender. 16 pairs: Director- 8 male, 8 female; Matcher 1- 7 male, 8 female, 1 self-describe), a speech agent was introduced as the third participant. To establish its presence, the experimenter presented a Google Nest Mini and simulated connecting it to a laptop on the opposite side of the divider, out of the participants' view. Once 'connected,' the experimenter simulated the device's activation by playing a pre-recorded audio file through a hidden speaker via their tablet. This audio announced that the 'speech agent with image recognition capability' was connected and ready to start. The experimenter then informed the participants that the agent was synced to its own session and would be responsible for selecting the images it recognised in real-time, but it was in fact controlled by the experimenter in a Wizard of Oz (WoZ) paradigm. All speech agent audio was generated using Microsoft Zira, an English (United States) text-to-speech voice provided in the Windows operating System \cite{microsoft_microsoft_2026}. As in the human condition, verbal feedback (i.e. \textit{“I am ready”}) was always delivered by the agent (triggered by the experimenter) after the Director had stopped describing the shape.

\subsubsection{Measures}
To assess the hypotheses identified in Section \ref{ResearchAims}, similar to previous work \cite{yoon_contextual_2019}, we focus on the following measures, derived from the Director’s descriptions within the second phase \textit{(Testing trials)} within the study:

\paragraph{\textbf{Conceptual pact reuse}} - We measured whether the Director reused the conceptual pact that had been established with Matcher 1 in phase one of the study with Matcher 2 (i.e., the newly introduced third partner - either human or agent) in phase two. Reuse during phase two of Director and Matcher 1’s agreed descriptions from the end of phase one was coded as a binary variable (0= not reused; 1= reused). It was scored 1 if the original dyad formed a pact of an image (e.g. \textit{“It looks like a Treehouse”}) by the last trial of phase one \textit{(Sorting Trials)} and then the director repeated that conceptual pact (e.g. “Treehouse”) when describing the same image to Matchers 1 and - critically - Matcher 2 in phase two \textit{(Testing Trials)}.

\paragraph{\textbf{Elaboration}} - As in prior work \cite{yoon_contextual_2019}, we also measured whether the director provided an elaborated description of the established conceptual pact when describing the item to both Matchers in phase two (binary variable: 0 = not elaborated; 1 = elaborated). For instance, if the director used the description \textit{“It looks like a Treehouse”} in the last trial of phase one, and \textit{“It looks like a treehouse, with two rectangles coming out of a thick arrow, at the bottom and right”} in phase two, this was categorised as an elaborated description as the director included additional content beyond that contained in the corresponding description from the last trial in phase one. 

\paragraph{\textbf{Abandonment}} - We measured whether the director did not reuse the previous pact developed with Matcher 1 in phase one to describe tangrams in phase two with Matchers 1 and 2 (binary variable: 0 = reused; 1 = abandoned). An example of abandonment would be if the director used \textit{“It looks like a Treehouse”} in the last round of phase one but used a new term \textit{“It looks like a rocket”} in phase two.

\paragraph{\textbf{Disfluency}} - We also measured the occurrence of disfluency within Director descriptions as an index of linguistic planning difficulties \cite{clark_UmAndUh_2002} in phase two trials (binary variable: 0 = no disfluencies; 1 = disfluencies present). Disfluencies were defined as the presence of filler words (e.g., \textit{“uh”, “um”}) or lengthened definite articles (e.g., \textit{“thee” instead of “the”}). This coding and conceptualisation follows that of previous work on multiparty communication \cite{yoon_contextual_2019}. 

\paragraph{\textbf{Description Length}} - Consistent with prior work \cite{yoon_contextual_2019}, we measured the length of the Director’s description within phase two. Description length consisted of the number of words used by the Director to describe each tangram image, including both function (i.e. words that contribute to the syntax of the utterance, e.g., conjunctions – \textit{“and/but”}, particles – \textit{“up, on down”}) and content words (words that contribute meaning to the utterance, e.g., nouns - \textit{“rocket”}, verbs – \textit{“flying”}, adjectives – \textit{“big”}).

\section{Analysis \& Results} \label{Results}
\subsection{Analysis Approach} \label{AnalysisApproach}
Due to the binary nature of the variables, we analysed conceptual pact re-use, elaboration, abandonment and disfluency use using binary logistic mixed-effects models, implemented in R (Version 4.5.1 \cite{r_core_team_r_2025}) using the lme4 package (v1.1.37 \cite{bates_fitting_2015}). In each model, partner type (with Agent set as the reference level) was included as the fixed effect. In terms of random effects within each model, maximal random effect structures governed by the experimental set-up \cite{barr_randomEffects_2013} were initially included. If this did not converge, random effects were simplified until convergence was reached, whilst also removing highly correlated random effects. Full model syntax and reporting for each analyses are included in the Supplementary Material. Random intercepts for participants (ID) and items (Tangram images) were included to account for variability across individuals and items. Description length was analysed using a linear mixed-effects model. The model included partner condition (agent vs human), experiment phase (Round 5 Sorting Trial- Phase 1 vs Testing Trial- Phase 2) and their interaction as fixed effects, alongside by-participant random intercepts and slopes for experiment phase and by tangram image random intercepts.

\subsection{Results}
\textit{\textbf{Conceptual Pact Reuse:}} There was no statistically significant effect of partner type on the log odds of reusing the same conceptual pact that had been formed in the previous phase with Matcher 1 ($\beta$ = 0.98, SE = 0.61, z = 1.59, p = .112). That is, directors did not statistically significantly differ in whether they reused the pacts previously created with Matcher 1 when describing these items to a new Human or Agent partner that lacked knowledge of the pacts (i.e. Human or Agent Matcher 2). Therefore, H1 is not supported.  

\begin{figure}[h] 
    \centering
    \includegraphics[width=0.5\textwidth]{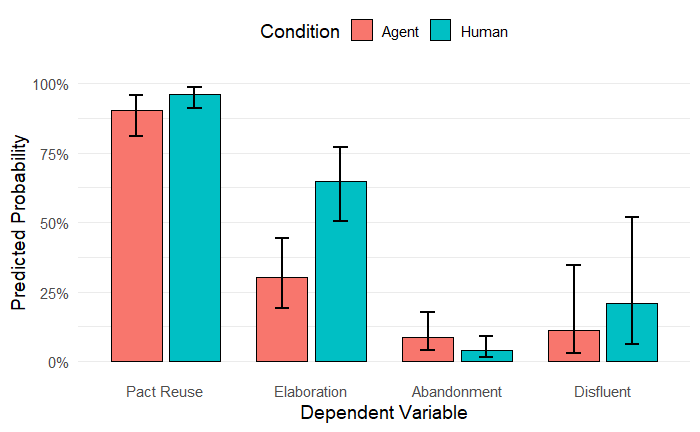} 
    \caption{Predicted probabilities of each communicative behaviour by partner type (Agent vs. Human). Error bars represent 95\% confidence intervals.} 
    \label{fig:3}
\end{figure}

\textit{\textbf{Elaboration:}} A statistically significant effect of partner type was observed for Elaboration ($\beta$ = 1.45, SE = 0.42, z = 3.49, p < .001- see Fig. \ref{fig:3}). Supporting H2, Participants were more likely to produce elaborations when describing the tangram images when interacting with a Human compared to an Agent Matcher 2. 

\textit{\textbf{Abandonment:}} There was no statistically significant effect of partner type on conceptual pact abandonment ($\beta = -0.83, SE = 0.61, z = -1.37, p = .172$). Directors did not statistically significantly vary in the extent to which they abandoned the conceptual pact formed in phase one with Matcher 1 when describing the tangrams to either a Human or Agent Matcher 2. H3 is therefore not supported. 

\textit{\textbf{Disfluency Use:}} Similarly, there was no statistically significant effect of partner type on the use of disfluencies when describing the tangrams to either a Human or Agent Matcher 2 ($\beta$ = 0.75, SE = 1.05, z = 0.72, p = .474). Therefore, H4 is not supported. 

\begin{figure}[h] 
    \centering
    \includegraphics[width=0.5\textwidth]{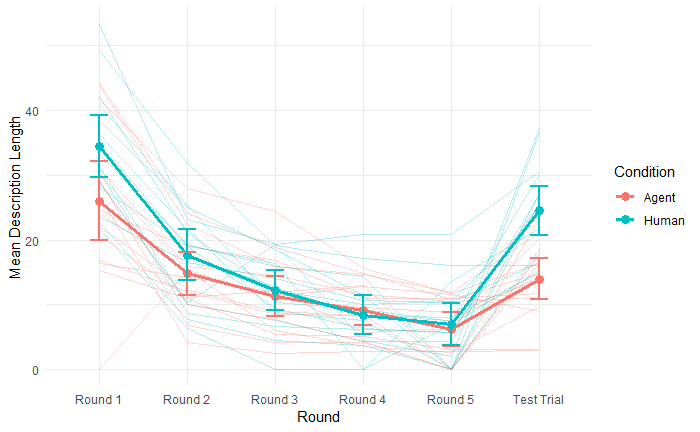} 
    \caption{Mean Director description length across rounds by partner type (Agent vs. Human). \vspace{-5mm}} 
    \label{fig:Lengths}
\end{figure}

\begin{figure}[h] 
    \centering
    \includegraphics[width=0.5\textwidth]{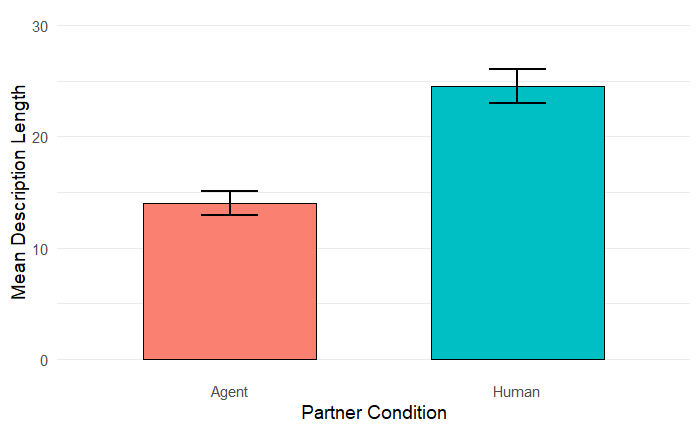} 
    \caption{Mean values across partner type (Agent vs. Human) during the Test Trial round (Agent = 21.61, Human = 26.30). Error bars represent 95\% confidence intervals.}
    \label{fig:5}
    \vspace{-5mm}
\end{figure}

\textit{\textbf{Description Length:}} There was a statistically significant effect of phase — Sorting Trials Round 5 (Phase 1) vs the Testing Trial (Phase 2) — on description length ($\beta$ = 5.94, SE = 1.93, t = 3.09, p = .004). Participants increased their description lengths during the Testing Trial (M = 19.3, SD = 11.9) compared to Round 5, the final round of the Sorting Trials (M = 8.69, SD = 6.36; see Fig. \ref{fig:Lengths}). This suggests that, across both partner conditions, participants used longer descriptions to accommodate the newly introduced partner. There was also a statistically significant interaction effect between phase and partner condition ($\beta$ = 9.30, SE = 2.73, t = 3.41, p = .002), indicating that participants increased their description length from Round 5 of the Sorting Trials (Phase 1) to the Testing Trial (Phase 2) when Matcher 2 was a human (Round 5: M = 9.31, SD = 7.27; Testing Trial: M = 24.6, SD = 12.4) than when Matcher 2 was an agent (Round 5: M = 6.06, SD = 5.22; Testing Trial: M = 14.0, SD = 8.42). As illustrated in Figure \ref{fig:Lengths}, description lengths decreased across the five sorting rounds as conceptual pacts became established before increasing when a naïve third partner was introduced in the Testing Trial. Figure \ref{fig:5} further shows that, although description lengths increased for both partner types in the Testing Trial, participants produced longer descriptions overall when the new partner was human rather than an agent. This suggests that, although participants used longer descriptions for partners that lacked shared knowledge in the dialogue, they did this less so for agent partners. Therefore, H5 is supported. 

\paragraph{Summary:} Overall, these results suggest that the type of Matcher 2 partner significantly influenced elaboration. Participants elaborated on the previously developed pact more frequently in their description when engaging with a third partner (Matcher 2) that did not share the knowledge of the pact constructed with Matcher 1, when that third partner was a human compared to an agent. Reflecting this, although participants increased the number of words for both new human and agent partners, participants also tended to use more words in their descriptions when describing the tangrams to a human Matcher 2 than to an agent Matcher 2. These findings give support for H2 and H5.

\section{Discussion}
Successful collaborative communication relies on the establishment and maintenance of common ground between speakers \cite{clark_grounding_1991, clark_using_1996, horton_when_1996}, using this to ensure the language we produce is felicitous to our partners, termed audience design \cite{bell_language_1984}. Our study builds on work demonstrating audience design within dyadic human-agent dialogue (e.g. \cite{rothwell_comparison_2021, cowan_whats_2019}), by investigating how audience design and use of common ground occur in multiparty human-agent interactions. Audience design in particular is a challenge in multiparty contexts, as speakers must manage common ground and tailor their utterances across multiple dialogue partners, who vary in the knowledge they share with group members \cite{anderson_achieving_2006, branigan_perspectives_2006}. It is critical to investigate how this impacts multiparty human-agent interaction in order to develop a deeper understanding of the social nature of collaborative AI interactions \cite{dafoe_cooperative_2021}, particularly in multiparty human-agent collaborative teams. Using a controlled, two-phase multiparty referential communication game, we found that participants consistently reused established conceptual pacts when a naïve third partner was introduced to the interaction. Notably, this reliance on prior common ground occurred regardless of whether the new, ungrounded partner was a human or a speech agent. Yet people also tended to elaborate their descriptions more to help a partner that had less common ground when they were a human as opposed to an agent, designing their descriptions to take into consideration this lack of shared knowledge. This suggests that, contrary to current accounts of audience design in dyadic human-agent communication, people may take an agent’s communicative needs into account less in comparison to a human partner's. 

\subsection{Conceptual pact use in multiparty audience design}
Our results show that speakers consistently preferred to reuse established conceptual pacts and that this occurred across conditions (see Fig. \ref{fig:3}), whether the new partner that lacked this common ground with the speaker was human or an agent. This suggests that, once a referential expression has been grounded between human partners, it becomes part of the interlocutors' shared knowledge, informing a speaker’s subsequent turns, even in human-agent multiparty interactions \cite{brennan_conceptual_1996, clark_grounding_1991, yoon_aim_2018, yoon_contextual_2019}. The pattern observed in our results aligns with a broader principle of least collaborative effort \cite{clark_referring_1986}, whereby reusing conceptual pacts that are shared with some but not other members of the dialogue is consistent with speakers reusing pacts as a way to achieve sufficient mutual collective understanding while minimising collective cognitive and communicative effort. That is, reusing already established pacts may be an example of an initial optimising strategy to facilitate effective communication across both partners. As these pacts have been mutually negotiated with another partner in the dialogue, using them as an initial conceptualisation (and not abandoning them in the presence of a new partner) may be seen as the best option for initial mutual collaborative understanding. Indeed, such a strategy makes sense in terms of reducing conversational labour. If the majority of addressees are thought to be familiar with a referential label, then speakers may be less inclined to produce new descriptions, as these incur additional effort and increase the risk of miscommunication \cite{yoon_audience_2019}. Moreover, if a particular conceptualisation has been successfully mutually established with one partner, speakers may assume that any other partner would also be able to adopt that conceptualisation, i.e. that it is likely to be easily comprehensible for any partner \cite{Branigan_dialoguesEasy_2011}. Speakers may therefore reuse conceptual pacts more generally as an efficient, group-level coordination strategy, while also adjusting the informativeness of their descriptions in response to their dialogue partners. 
That said, our results also showed that speakers were less sensitive to an agent's than a human's communicative needs, elaborating less on the previously developed conceptual pacts for a less knowledgeable agent than a human. In other words, speakers were more sensitive to the distribution of knowledge across human interlocutors, accommodating strongly to the least knowledgeable human within human multiparty dialogues \cite{yoon_learning_2017, yoon_audience_2019, yoon_contextual_2019}. In contrast, speakers showed less adaptation to partner specificity when an agent was introduced. The strong adaptation in the human condition aligns with human-human multiparty dialogue findings \cite{yoon_adjusting_2014, yoon_learning_2017}, whereby speakers adapt and elaborate upon their utterances to take into consideration the knowledge states of addresses across the group, even within multiparty contexts. That is, they \textit{aim low} and design their utterances such that the least knowledgeable addressee can understand them \cite{yoon_aim_2018}. In comparison, the reduced partner adaptation in the agent condition suggests that although speakers take the knowledge state of an agent partner into some consideration in multi-party human-agent dialogue, they adapt their utterances to reflect this knowledge state to a lesser extent than in multiparty human-human dialogue.
This pattern is consistent with some egocentric accounts of language use, which suggest that interlocutors often default to reusing previously established conceptual pacts rather than fully adjusting to a new partner's perspective \cite{barr_anchoring_2002}. In human-agent contexts, the reduced level of accommodation becomes more distinct; indeed, previous work has even highlighted that agents can frequently be ignored when conducting complex collaborative tasks \cite{jaber_cooking_2024}.

However, this reduced adaptation does not mean Directors completely ignored the agent's naïve status. As seen in Figure \ref{fig:Lengths}, Directors still increased their description lengths from Round 5 (Phase 1) to the Testing trial (Phase 2). This indicates that audience design is indeed occurring during human-agent interactions, though it manifests to a lesser extent than with human partners. This difference likely stems from how speakers mentally model their interlocutors and approach common ground. As \citet{clark_goodConversation_2019} notes, the threshold for common ground is fundamentally different with speech agents due to lower user expectations of conversational depth. As users of conversational systems view speech agents as functional tools rather than social partners, their communication becomes highly transactional, resulting in the lower description length observed in the findings (See Fig. \ref{fig:5}). Furthermore, \citet{clark_goodConversation_2019} also noted that users generally do not want to actively co-construct shared meaning with a machine; instead, they may expect the system to take on more of the conversational labour. That is, much like providing less background context to an expert compared to a novice, speakers are still making an active effort to adjust, but they may be operating under the assumption that the machine requires less explicit elaboration to reach the correct answer \cite{isaacs_references_1987, bromme_how_2005, yoon_audience_2019}. Our results therefore build on previous studies, showing that within multiparty dialogue, audience design manifests differently when interacting with machine partners compared to humans. 

\subsection{Partner type, communicative flexibility \& utterance elaboration}
As highlighted above,  partner type influenced the speaker’s audience design in the multi-party collaboration. This may have also been due to the interpretation of the flexibility of the partners.  Effective communication in multiparty settings requires an additional layer of perceived communicative flexibility from the speaker, where partner-specific adaptation depends on the ability to maintain and access distinct representations of shared knowledge and capabilities of different interlocutors \cite{yoon_aim_2018}. When the less knowledgeable partner was human, speakers appeared to treat them as capable of understanding and benefiting from additional information, elaborating and increasing their description length. However, it may be that people perceived the agent as more rigid in their capabilities, meaning that speakers were less likely to engage in partner-specific adjustments. Therefore people’s perceptions of the capability of agents as dialogue partners (termed \textit{partner models} \cite{doyle_what_2021}) may lead people to conduct audience design in terms of adapting lexical choices (e.g. lexical alignment\cite{branigan_role_2011}; lexical choices \cite{cowan_whats_2019}) but also lead them to assess the potential success of specific audience design strategies in human-agent dialogue. Participants may have not deemed the agent capable of successfully understanding the elaboration needed to support their information needs in multiparty collaboration and thus did not execute typical audience design strategies seen in human-human multiparty dialogue. Interactions with machines often fall short of human–human communication in terms of seamlessness, effortlessness, and satisfaction \cite{dar_when_2020}, and users report lower anticipated communication quality when interacting with chatbots than with human partners \cite{zhou_talking_2023}. Indeed, research has consistently highlighted that conversational agents are conceived as at-risk dialogue partners \cite{branigan_linguistic_2010, cowan_voice_2015, cowan_whats_2019, luger_like_2016, jaber_cooking_2024, oviatt_linguistic_1998}.  Therefore, the adaptation differences seen in our study may be influenced not only by knowledge differences between dialogue participants but also by the perceived abilities of the interlocutor being able to process, understand and use additional information. Specifically, users may adapt their approaches to match the capabilities of the machine \cite{suchman_plans_1987, hornbaek_dialogue_2025}. Future work should look to use tools to assess people’s perceptions of agent capabilities (e.g. Partner Modelling Questionnaire - \citet{doyle_partner_2025}) so as to identify more clearly how perceptions of flexibility and communicative capability impact the use of more complex audience design strategies in human-agent dialogue in both dyadic and multiparty interactions. 

\subsection{Implications for multiparty human-agent dialogue}
These findings have implications for future research in human–agent dialogue, particularly towards the design considerations of conversational AI in multiparty contexts. Although speakers establish and reuse established conceptual pacts across partner conditions, from the findings, we see that they tend to elaborate less when interacting with agents, even though this is an effective audience design strategy based on knowledge state.  To address this, conversational systems taking part in multiparty dialogue could be designed not only to provide responses but also to actively encourage richer and more descriptive input from the user through clarification prompts and follow-up questions, highlighting their knowledge asymmetry. This, along with other ways of making shared knowledge more salient, could lead to changes in perceptions of the system's capabilities as a dialogue partner as well as ensuring more successful multiparty collaboration in dialogue. It is also important to consider that, as observed in previous work \cite{porcheron_voice_2018, clark_goodConversation_2019, jaber_cooking_2024}, conversational agents are often treated as secondary participants to dialogue or tool-like systems, where users rarely engage in conversation, but tend to utilise the system’s outputs in their interactions amongst other humans as a functional resource. Thus, to encourage a deeper engagement from users, it is crucial to shift the user perception of conversational-AI systems from this tool-like functional resource to an active conversational collaborator, like a teammate. Related research highlights that to achieve this, conversational-AI systems need to be designed to be aware of socially shared settings, monitoring group dynamics for possible ‘trigger events’, such as hesitations, disfluencies or misaligned perspectives, and be proactive participants in dialogue \cite{edwards_human-ai_2025}. Indeed, the role of the agent has also been shown to be important in the presence or absence of audience design in dyadic human-agent interaction \cite{pena_audience_2023}. Therefore, emphasising the agent role may also be imperative to ensure that users can identify appropriate audience design strategies when collaborating in human-agent teams.

\subsection{Limitations \& Future Work}
While this study provides useful insights into pact sharing in multiparty human-agent dialogue, several limitations should be noted. 
Firstly, the primary focus of this experiment was on behavioural outcomes, and was a highly controlled WoZ interaction with human participants' and the agent's input on the testing trials restricted to minimal feedback, making it less representative of natural multiparty collaborative dialogue. When explicit feedback is available, speakers naturally rely on partner cues to assess mutual understanding or request clarification \cite{koulouri_exploring_2009, wu_how_2013}; without it, they must spend significantly more time planning their utterances. Because of this shift in cognitive effort, future research in human-agent dialogue should manipulate the availability of feedback. Doing so is essential for understanding how users adapt their utterance planning and allocate perspective-taking resources during interactions. Additionally, while other studies on speech agents have examined language behaviour alongside participants' partner models \cite{Jacka_Disfluent_2025, gessinger_chatgpt_2025, edwards_human-ai_2025}, our study did not capture these representations, nor did it include qualitative methods such as post-task interviews to further understand the participants' reasoning processes. Including such measures would have offered deeper insight into the strategies participants employed, and could have helped explain the observed differences in elaboration across partner types, particularly given the influential role that partner models play in shaping user expectations and audience design behaviours \cite{doyle_what_2021}. Lastly, it is also important to acknowledge that, inherently, the goal-oriented nature of the director-matcher task would likely influence the degree of grounding observed. As these tasks motivate participants to use more linguistic resources to ensure mutual understanding \cite{dideriksen_quantifying_2023}, the communicative patterns seen here may differ in less structured or naturalistic settings. Future work could explore this and how varying tasks can alter the language mechanisms in human-agent dialogue. 
\section{Conclusion}
This study investigated how speakers manage shared knowledge in multiparty human-human and human-agent dialogue, revealing both similarities and key differences in communicative behaviour. Consistent with grounding theories, participants reliably reused established conceptual pacts across partner types, suggesting that common ground functions as a stable and efficient resource for coordination \cite{brennan_conceptual_1996, clark_grounding_1991, yoon_aim_2018}. However, participants showed a reduced partner-specific adaptation towards naive agent partners. They engaged in audience design more readily, elaborating upon their established pacts, and adding more detailed descriptions when addressing a naive human partner. This indicates that while speakers are sensitive to differences in knowledge states in human–human interaction in ways that strongly shape their language use, they may adopt a more egocentric or efficiency-driven audience design approach in human–machine contexts, potentially treating agents as secondary participants or tools.

\begin{acks}
This work was supported by Research Ireland through the Centre for Research Training in Digitally-Enhanced Reality (d-real) [18/CRT/6224] and the ADAPT Centre for AI-Driven Digital Content Technology at University College Dublin [13/RC/2106\_P2].
\end{acks}

\bibliographystyle{apalike}
\bibliography{Grounding_Bib/Grounding_Bib}

\clearpage
\onecolumn

\appendix
\section{Example images of the experiment phases.}

\subsection{Example Image of Sorting Trail (Phase 1)} \label{A1}
\begin{figure}[h]
    \centering
    \includegraphics[width=0.7\textwidth]{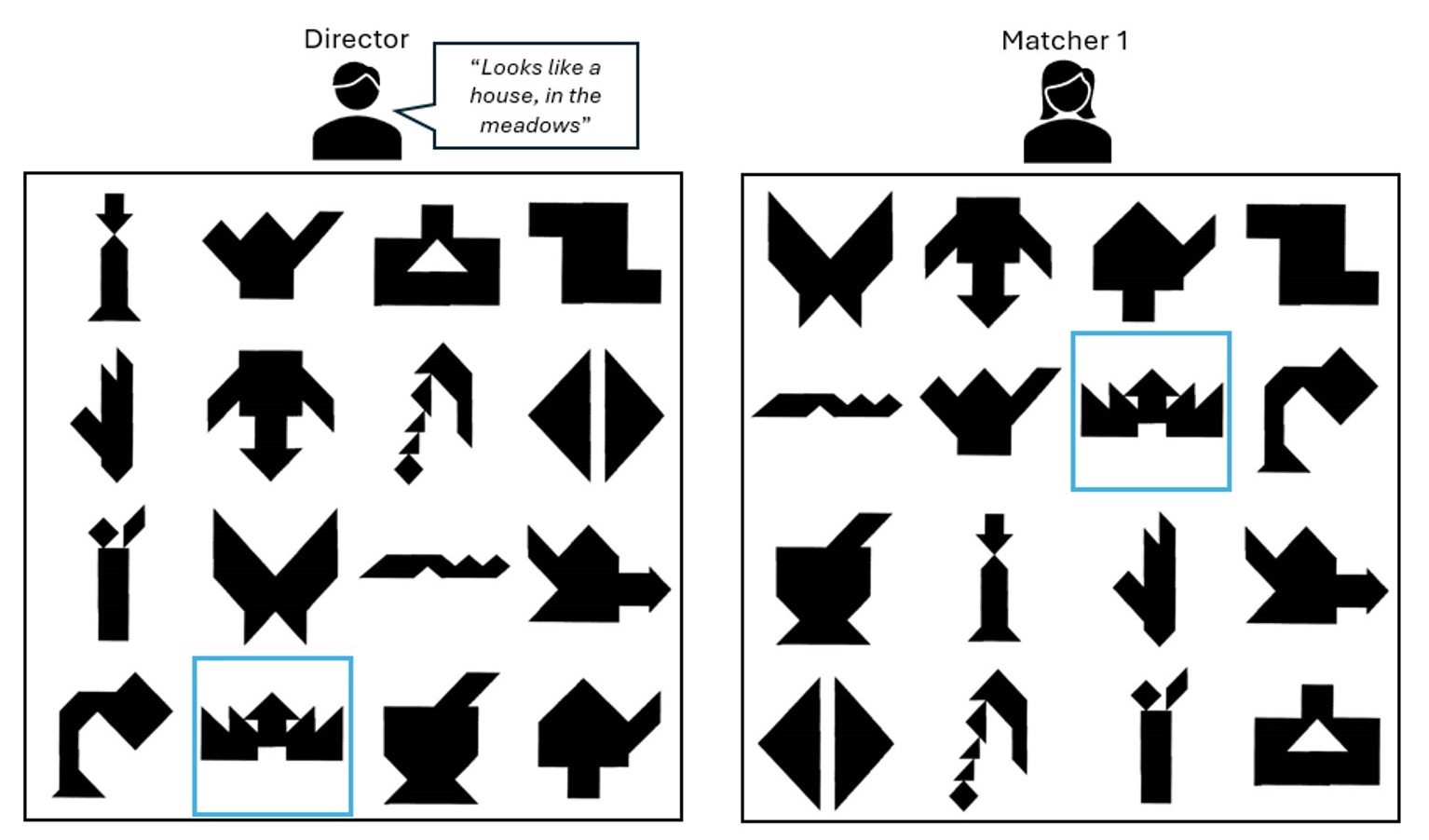} 
    \caption{Example of Sorting Trial (Phase 1) in the referential communication task. The Director (left) views a fixed 4 × 4 grid and describes a target tangram, while the Matcher (right) sees the same images in a randomised arrangement and identifies and places the item accordingly, thereby supporting the formation of shared referential labels (i.e. conceptual pact).}
    \label{fig:1}
\end{figure}

\subsection{Example Image of Testing Trail (Phase 2)} \label{A2}
\begin{figure}[h] 
    \centering
    \includegraphics[width=0.7\textwidth]{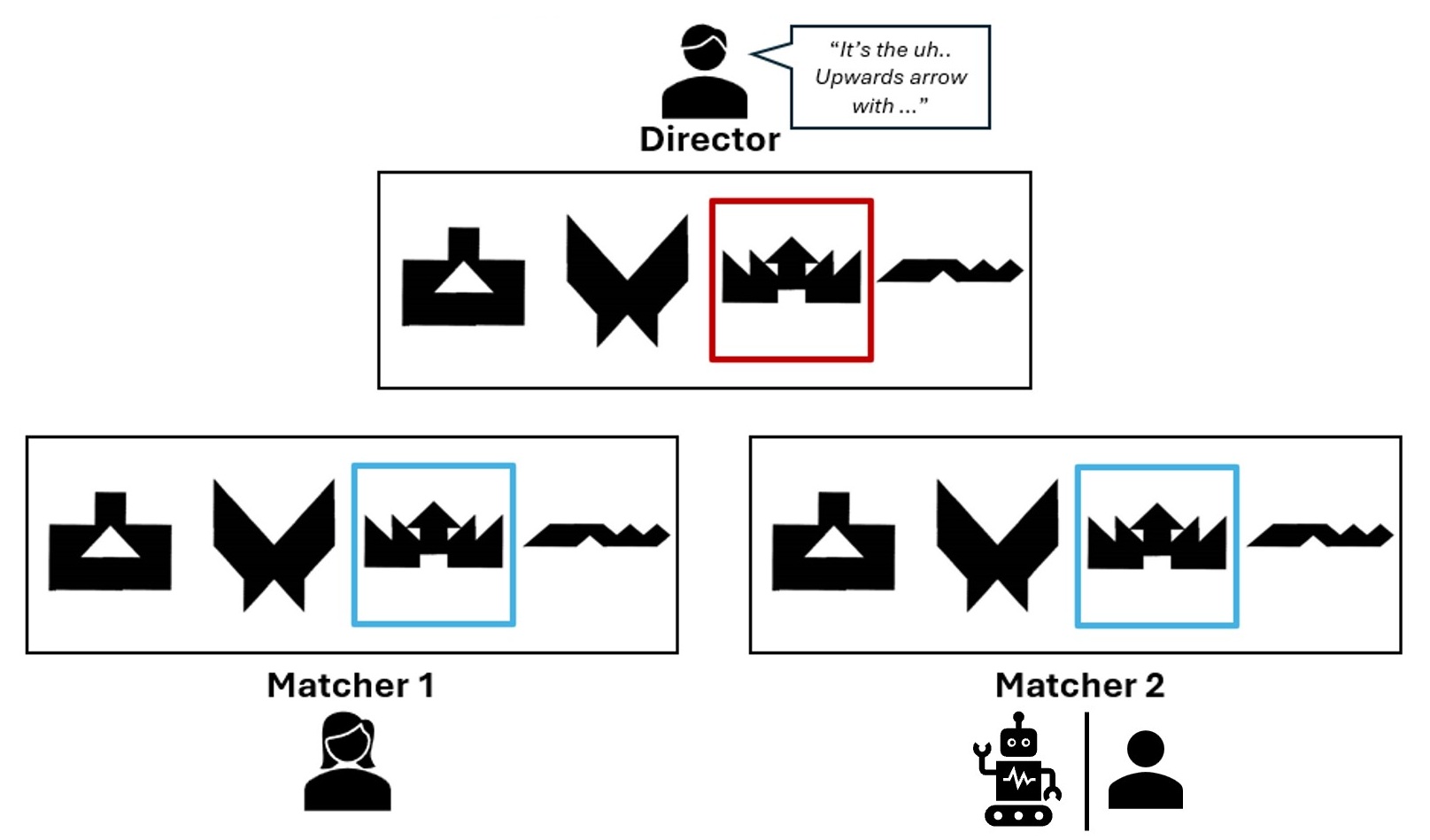} 
    \caption{Example of a Testing Trial (Phase 2) in the referential communication task. The Director (top) describes a target tangram (highlighted in red) from a set of four images, while Matcher 1 and Matcher 2 (bottom) view identical sets and independently select the intended referent based on the Director’s description.}
    \label{fig:2}
\end{figure}

\end{document}